\documentclass[10pt]{article}
\usepackage{tabularx}
\usepackage{booktabs}
\usepackage[letterpaper]{geometry}
\usepackage{hicss}
\usepackage{times}
\usepackage[none]{hyphenat}
\usepackage{url}
\usepackage{latexsym}
\usepackage{minted}
\usepackage{indentfirst}
\usepackage{graphicx}
\graphicspath{{images/}}
\usepackage[
    style=apa,
  ]{biblatex}
\title{The Scaffold-Adoption Paradox: A Design-Based Research Study of Self-regulated Learning Tool in Higher Education}

 \author{Aarjan Ghimire \\
  University of Victoria \\
  {\underline{ aarjang@uvic.ca}} \\ \And
  Bachan Ghimire \\
  University of Victoria \\
  {\underline{ bachan48@uvic.ca}} \\ \And
  Allyson Hadwin \\
  University of Victoria \\
  {\underline{ hadwin@uvic.ca}} \\ \And
  Daniela Damian \\
  University of Victoria \\
 {\underline{ danielad@uvic.ca}} \\ \\
}

\begin{document}
\maketitle

\begin{abstract}
Self-Regulated Learning (SRL) is critical for academic success in higher
education, yet tools designed to support SRL rarely achieve sustained
adoption. This paper presents a Design-Based Research study of a Learning
Management System integrated dashboard co-designed with students at a 
Canadian university across two program cycles. Despite iterative 
refinement, active engagement declined by 73\% within four weeks of 
deployment. Drawing on interaction logs, surveys, and interviews, we identify
three barriers to adoption: Ecosystem Friction, Workflow Redundancy, and
Cognitive Overhead. We use these to show how the scaffold-adoption
paradox, in which the features offering the greatest self-regulatory
benefit impose the highest cognitive demands, plays out in a live
deployment, and we propose design principles for SRL scaffolding that
complements rather than replaces the workflows students already have.
\end{abstract}

\subsubsection*{Keywords:}

Self-Regulated Learning, Design-Based Research, Learning Management Systems, Ed-Tech, Task Planning.


\section{Introduction}

Educational Technology (EdTech) has transitioned from passive content delivery
systems to complex digital ecosystems that aim to augment learners' cognitive and
metacognitive capabilities. Self-Regulated Learning (SRL), the process by which 
learners purposefully plan, monitor, and regulate their cognition and behavior, 
has long been recognized as a cornerstone of academic achievement 
\parencite{winne1998studying, zimmerman2002becoming}. In higher 
education, the pervasive use of Learning Management Systems (LMS) 
such as Brightspace\footnote{https://www.d2l.com/brightspace/} has 
amplified the need for these skills, as students must navigate high 
information density across multiple courses and resources with minimal external guidance.

LMS platforms, however, function mainly as content repositories and
rarely support the metacognitive work that sustains the learning cycle
\parencite{chtouki2025investigating}. Learning analytics dashboards and
SRL-aware tools have emerged to fill the gap
\parencite{jivet2017awareness, matcha2019effects}. Many run into what we
call the \textit{scaffold-adoption paradox}: the features with the
greatest theoretical value, such as task decomposition and goal setting,
demand the most effort to use. Students abandon them for simpler tools
that get the immediate work done.

This study examines this paradox through a Design-Based Research (DBR)
project centred on an LMS-integrated dashboard built at recurring 
community-engaged program called INSPIRE at University of 
Victoria. The tool aggregated assignment deadlines and 
helped students break work into manageable pieces, bridging the LMS and 
student planning through established SRL models
\parencite{winne1998studying, winne2018theorizing}. Despite co-designing
with students and experts, deployment revealed a stark adoption
gap. We had intended
to examine how the tool influenced students' SRL capabilities;
non-adoption made that question unreachable without first asking what
prevented engagement.

That shift produced two directions of inquiry. The immediate priority was
understanding why students did not use a tool built on their own stated
needs. Building and deploying across two program cycles also raised
broader questions about developing EdTech inside a university. We address
both:

\noindent \textbf{RQ1:} What factors cause non-adoption of SRL tools
    among university students?\\
\noindent \textbf{RQ2:} What challenges and opportunities exist in
    developing SRL tools in university settings? \\

By triangulating over 21,000
interaction logs, surveys, interviews, and expert review, we identify
what drove disengagement, discuss the challenges and opportunities that 
emerged through our deployment, and offer practical design recommendations for 
institutions building LMS-based EdTech tools.


\section{Literature Review}

\subsection{SRL in Online Environments}
SRL matters more as digital environments multiply and fragment academic
tasks \parencite{zimmerman2002becoming}. Systems like Brightspace
centralize course content and rarely scaffold the planning and monitoring
students need \parencite{matcha2019effects}. Systematic reviews find that
analytics dashboards tend to visualize traces of \emph{enactment}, such as
logins and resource clicks, while neglecting the earlier work of task
definition and goal setting \parencite{sedrakyan2020linking}. The phases
that set up everything downstream go unsupported by the platforms students
open every day.

\subsection{The Winne and Hadwin Model of SRL}
Where other models foreground motivation or development, Winne and
Hadwin \parencite{winne1998studying,winne2018theorizing} treat
self-regulation as information processing. Four loosely sequential phases
structure the account. In \emph{(1) Task Definition}, the learner works out
what a task actually requires from instructions, prior experience, and
whatever cues the environment offers. In \emph{(2) Goal Setting and Planning},
they set criteria for what counts as done and choose an approach. In
\emph{(3) Enacting Study Tactics}, they carry it out. In \emph{(4) Metacognitive
Adaptation}, they judge how it went and revise for next time. The phases
recur rather than run strictly in order \parencite{panadero2017review}.

Each phase runs on the same internal architecture, which the model labels
\textbf{COPES}. \textbf{C}onditions are the resources and constraints in
play, both external, such as deadlines and available time, and internal,
such as prior knowledge and energy. \textbf{O}perations are the cognitive
tactics applied. \textbf{P}roducts are what those tactics generate.
\textbf{E}valuations are comparisons of a product against \textbf{S}tandards,
the criteria the learner holds it to, and these generate the monitoring
signal driving adaptation.

The architecture is useful for design because it separates what a tool can
supply from what it cannot. Aggregating deadlines changes external
Conditions. Prompting task breakdown supplies an Operation. Standards
belong to the student, and Evaluations depend on the student comparing
their own work against them. \textcite{molenaar2019designing} argues that
technology becomes effective when it helps learners align external
conditions with internal standards. Most LMS-based tools
act on Conditions and Operations and leave Standards and Evaluations
alone.

\subsection{The Scaffold-Adoption Paradox}
Reviews of AI and educational technology \parencite{lim2023effects} show
an imbalance in digital support. Tools assist the \textit{Enactment} phase
well, through reminders and intelligent tutoring, while few scaffold
\textit{Task Definition} and \textit{Adaptation} effectively. Hence the
paradox: the tools offering the most planning value demand the most effort
to start, and students fall back on paper planners and mobile calendars
\parencite{bodily2017review}.

Cognitive Load Theory \parencite{sweller2011cognitive} explains the
mechanism. A tool that introduces extraneous load, whether by teaching a
new interface, requiring manual decomposition, or living in a separate
application, invites a quiet cost-benefit calculation. When effort exceeds
perceived utility, abandonment follows even where students acknowledge the
long-term value. The intention-behaviour gap
\parencite{sheeran2016intention} compounds this: wanting to plan better
rarely survives a heavy week.

The underlying tension is not new; \textcite{carroll1987paradox} described
the paradox of the active user, where people persist with inefficient
methods rather than spend time learning better ones.
\textcite{koedinger2007exploring} framed a related assistance dilemma,
since help given reduces the productive effort a learner would otherwise
expend. Our contribution is an account of how scaffolding can cost more
than it returns; the trade-off resolves across a semester of voluntary
use, where students were free to simply stop and where the logs captured
how often features are being used throughout.

\subsection{Workflow Congruence and Adoption}
Studies in non-intrusive design \parencite{martinez2015latux} suggest that the 
primary barrier to adoption is not a lack of features, but a lack of 
\textit{Workflow Congruence}, the degree to which a tool fits seamlessly into the 
student’s existing routines. If an SRL tool requires a student to step outside 
their primary workflow (e.g., Brightspace) to perform “meta-work” (e.g., task 
decomposition), the perceived cost of the operation often outweighs the perceived 
utility of the product. \textcite{venkatesh2003user} Unified Theory of Acceptance 
and Use of Technology (UTAUT) similarly identifies effort expectancy as a 
dominant predictor of behavioural intention: when cognitive resources are 
limited, the easiest-to-access tool wins, not necessarily the most effective one.

In an LMS environment, this effort dynamic pits external dashboards and 
standalone planning applications against deeply ingrained habits; such as Google 
Calendar, Notion, or paper notes. Unless an SRL scaffold is embedded directly 
within the primary LMS interface to eliminate transition friction, students 
naturally default to their path of least cognitive resistance. This 
individual-level friction is further amplified by systemic challenges; 
\textcite{tsai2017learning} observe that learning analytics and support 
initiatives stall less often on technical grounds than on institutional ones, 
such as unaligned policies and a failure to embed tools directly into core 
teaching workflows. Consequently, when an SRL intervention exists outside both 
the technical LMS interface and the mandatory pedagogical routine, it remains an 
optional "meta-work" task that students easily bypass.

\subsection{Establishing the Design Gap}
There is a discrepancy between the “ideal learner” envisioned by designers and 
the “pragmatic learner” who operates under time-constrained, high-pressure 
conditions \parencite{bodily2017review}. By utilizing DBR to analyze the low 
adoption of the tool, this study seeks to define the boundaries of automated SRL 
scaffolding and propose design principles that respect the cognitive economy of 
the student. Furthermore, to the best of our knowledge, current research lacks 
studies that systematically integrate SRL theoretical models into existing LMS 
infrastructure to enrich SRL capability. While many dashboards have been 
evaluated in experimental settings, few have been examined through the lens of 
sustained, real-world adoption--specifically, why they fail to transition 
students from planning to enactment \parencite{sousa2021applications}.


\section{Methodology}

We used Design-Based Research \parencite{barab2004design}, an iterative
approach integrating tool design and empirical inquiry in authentic
settings. This let us refine the tool across two iterations while
generating transferable design knowledge.
Table~\ref{tab:data-sources} summarizes the data sources.

\begin{table*}[t]
\centering
\caption{Data Sources, Participants, and Administration}
\label{tab:data-sources}
\begin{tabularx}{\textwidth}{p{2.4cm}p{3.0cm}rXp{3.4cm}}
\toprule
\textbf{Data Source} & \textbf{Purpose} & \textbf{N} &
\textbf{Composition} & \textbf{Administration} \\
\midrule
\multicolumn{5}{l}{\textit{Iteration I}} \\
\midrule
Interview 1 & Needs assessment & 8 &
Undergraduate students in various program & Voluntary sign-up \\
\addlinespace
Expert Review & Artifact evaluation & 2 &
Researchers in SRL and educational technology & Direct invitation \\
\addlinespace
Survey 1 & Formative evaluation & 175 &
Undergraduate, computer science and engineering, years 1--3 &
In-class, coordinated with instructors \\
\midrule
\multicolumn{5}{l}{\textit{Iteration II}} \\
\midrule
Interaction Logs & Deployment monitoring & 21,000+ events &
351 registered users & Automatic capture \\
\addlinespace
Survey 2 & Investigating non-use & 61 &
Undergraduate, computer science, engineering, and psychology, years 1--2 &
In-class, coordinated with instructors \\
\addlinespace
Interview 2 & Investigating non-use & 4 &
Undergraduate students, none of them active users &
Recruited from Survey 2 respondents \\
\bottomrule
\end{tabularx}
\end{table*}

\begin{table*}[ht]
\caption{Themes, Definitions, and Codes (Survey 2 and Interview 2)}
\label{tab:codebook}
\begin{tabularx} {\textwidth}{p{2.8 cm}Xp{5.2cm}}
\toprule
\textbf{Themes} & \textbf{Definition} & \textbf{Codes} \\
\midrule
Ecosystem Friction &
The digital distance and operational boundaries separating the platform from students' active, primary academic workspaces. &
\textit{Inconsistent/Absence of Assignment Data, Cross-Device Friction, Isolated Interface Access} \\
\addlinespace
Workflow Redundancy &
The operational overlap and friction introduced when the tool conflicts with a student's entrenched digital or analog habits. &
\textit{Fixed Digital Toolsets, Redundant Data Entry, Analog Planner Preference, Long-Term Tool Stability Concerns} \\
\addlinespace
Cognitive Overhead &
The perceived mental penalty and manual effort required to perform planning behaviors during periods of high academic stress. &
\textit{Manual Entry Aversion, Demand for AI/Automation, Reactive Task Triage} \\
\bottomrule
\multicolumn{3}{l}{
\footnotesize Code definitions and supporting quotes are available at
\textit{https://tinyurl.com/5n6sybpa}}
\end{tabularx}
\end{table*}

\subsection{Research Setting}

The tool was developed and deployed within a four-month, 
annually recurring community-engaged learning program called INSPIRE at University of Victoria.
Iteration I ran from May to August 2025 in development and September to
December 2025 in deployment. Iteration II refined and redeployed the tool
from January to April 2026.

\subsection{Iteration I}

Iteration I established the self-regulatory needs of students in the
program and produced an initial tool grounded in those findings.

Semi-structured interviews with eight undergraduates (Interview 1)
identified self-regulatory gaps and design requirements, focusing on how
students set goals, monitored progress, and sought help during team-based
work. Two researchers coded transcripts thematically following Braun and
Clarke \parencite{braun2006using}, resolving disagreements through
discussion. These findings, together with established SRL frameworks
\parencite{winne1998studying}, informed the first version of the tool.

We evaluated the first version of the tool through two parallel 
activities. First, two domain experts with backgrounds in SRL and educational 
technology independently reviewed the tool and provided written 
feedback on its features and alignment with SRL principles. Secondly,
Survey 1 collected formative feedback on usability and perceived
usefulness from 175 undergraduates through Likert and open-ended items. 
Together, the expert review and student survey produced a set of 
feature requests and design recommendations that we carried forward 
into Iteration II.

\subsection{Iteration II}

We revised the tool against the Iteration I findings, addressing feature
requests from students and experts and tightening its alignment with SRL
principles. We then deployed it at the start of the second program cycle
and logged interaction over four months. The logs captured 
over 21,000 interactions and revealed a pattern of low and declining 
engagement across the cohort. This usage decay was not anticipated 
given the co-design process that preceded deployment and prompted us 
to investigate the factors behind it.

To understand the adoption gap, we administered Survey 2 to 61 undergraduates 
and followed up with semi-structured interviews (Interview 2) with four
participants. Survey was administered during class visits arranged
with instructors rather than by open invitation, so the relevant
denominator is students present rather than an invitation list. This was on 
the ground that at the start of the term the tool was introduced to the 
classes visited; so we assume respondents had been made aware of the tool, though 
not that they had tried it. Survey 2 comprised five items. Two 
multi-select items asked which tools students used to manage their time 
and their tasks, establishing the
planning ecosystem the tool entered. One four-point item asked whether
they would use the tool, with options for using it as it stands, using it
with minor changes, using it only with major changes, or continuing with
their existing tools. Two open-ended items asked whether they had used the
tool and what they thought of it. The closed items were required and
the open-ended items optional; 20 of the 61 respondents answered the
latter. The complete instrument, including all response options and
per-option counts, is available at \textit{https://tinyurl.com/48kmu8jx}.

\subsection{Data Analysis}

Interview 1 served the needs assessment and was not carried into the
findings. Interview 2 transcripts were analyzed thematically
\parencite{braun2006using}, with two researchers coding independently and
resolving disagreements until consensus. The resulting codebook
(Table~\ref{tab:codebook}) was refined inductively and identifies three themes, 
Ecosystem Friction, Workflow Redundancy, and Cognitive Overhead, each grounded 
in students' own accounts of why they disengaged from the tool. Open-ended Survey 
2 responses were coded against the same codebook. The three themes were derived 
from what students wrote rather than built into the instrument. Closed 
items were analyzed descriptively, with multi-select items
reported as proportions of respondents. Interaction logs were processed
through frequency and temporal analysis to identify usage patterns and
drop-off points along with interaction rates across features. 
As the researchers were also the developers, we remained
attentive to bias; one co-author had no involvement in tool design or data
collection and served independently through coding and interpretation.


\begin{table*}[t]
\centering
\caption{Feature Mapping Across Design Iterations and Winne \& Hadwin SRL Phases}
\label{tab:feature_mapping}
\begin{tabularx}{\textwidth}{p{3.5cm}cp{3.5cm}X}
\toprule
\textbf{Feature} & \textbf{Iteration} & \textbf{Primary SRL Phase} & \textbf{Theoretical Basis / Intent} \\ \midrule
LMS API Integration & I, II & Task Definition (Conditions) & Reduces the cognitive load of information retrieval. \\
Kanban Board & I & Goal Setting & Visualizing workflow progression and task status. \\
Task Decomposition & II & Goal Setting (Products) & Scaffolding the breakdown of complex goals into sub-tasks. \\
Spaced Scheduling & II & Enactment & Promoting retention through interleaving and spacing. \\
Calendar Interoperability & II & Conditions (cross-phase) & Pushing structure into tools students already use. \\
To-Do List Interface & II & Goal Setting & Lowering UI complexity to increase perceived ease of use. \\
Braindump & I, II & Enactment (Operations) & Offloading task-unrelated thoughts. \\
Authentication & I, II & Infrastructure & Ensures data security and institutional trust. \\
\bottomrule
\end{tabularx}
\end{table*}

\section{Tool Description}

The tool is a dashboard that aggregates course deadlines into a single
student-facing planning interface; available to all students enrolled at the 
university, but advertised as a pilot within selected classes. It runs as a 
standalone web
application and connects to the institution's LMS through its API to pull
live course data, letting students plan without navigating the LMS
directly. Across two iterations it evolved from deadline aggregation into
an active planning environment.

\textbf{Iteration I.} The needs assessment found students struggling to
track deadlines spread across course shells with no unified space to
organize work. The first version pulled upcoming assignments from all of
a student's courses into one view, arranged on a Kanban board where tasks
could be prioritized, colour-coded, and labelled. A calendar view let
students schedule time manually. These features targeted task definition
by reducing the effort of organizing external course demands.

\textbf{Iteration II.} Expert review and student feedback called for
deeper planning support and better fit with existing workflows. The main
addition was a task decomposition interface for breaking a major
assignment into sequential sub-tasks, with an automated engine suggesting
time blocks based on deadlines. The Kanban board gave way to a minimalist
to-do list, reflecting student feedback about visual clutter. Recognizing
that many students already lived in external calendars, we added export
of scheduled tasks to applications such as Google Calendar and import of
personal schedules through a public feed.

\textbf{From student input to design decisions.}
Table~\ref{tab:feature_mapping} reads as a trail from what students told
us to what we built. Interview 1 participants described losing track of
deadlines across course shells, a problem of incomplete external
Conditions, so Iteration I prioritized API integration and a single
aggregated view. The same interviews surfaced difficulty knowing where to
start on large assignments, which belongs to Goal Setting, and the Kanban
board was our first attempt at it. Survey 1 and the expert review then
pulled in opposite directions: students found the board visually busy,
while the experts noted that arranging existing tasks is not the same as
planning them. Iteration II answered both by simplifying the interface and
adding task decomposition, the first feature aimed at generating Products
in the Goal Setting phase rather than displaying Conditions.

\begin{figure}[!ht]
    \centering
    \includegraphics[width=\columnwidth]{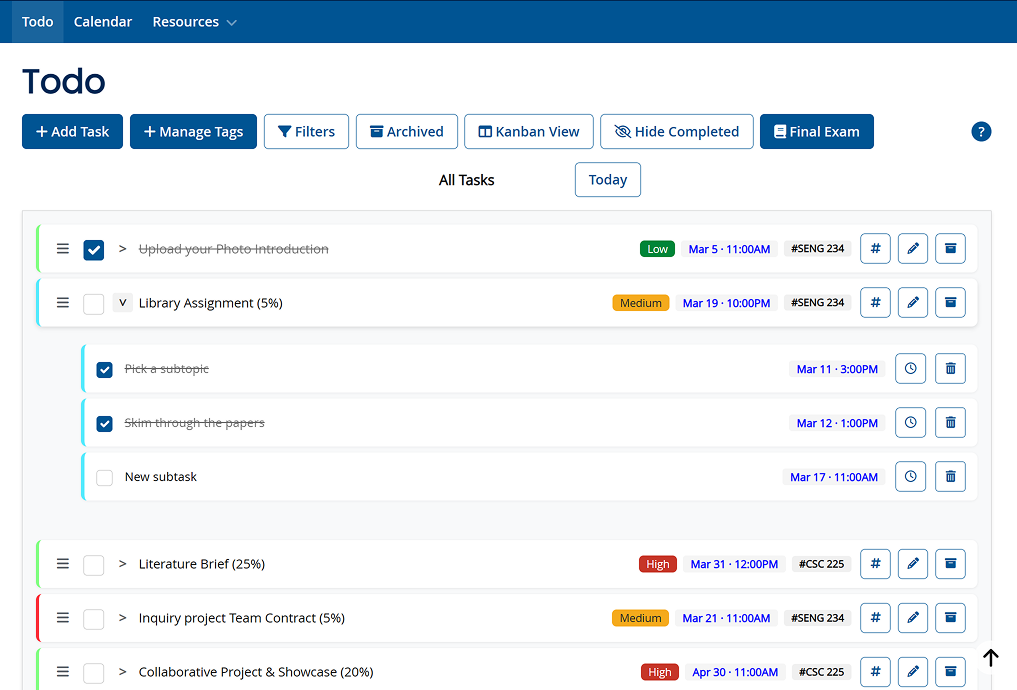}
    \caption{Tool interface layout during Iteration II, showcasing
    the task decomposition feature.}
    \label{fig: Tool Design}
\end{figure}

Table~\ref{tab:feature_mapping} maps each feature across both 
iterations to its primary SRL phase and functional intent. 
Figure~\ref{fig: Tool Design} shows the Iteration II interface, 
illustrating how a major LMS assignment is displayed alongside its 
sub-tasks and assigned calendar timelines.

\section{Findings}

Our two sources describe two different populations and answer two
different questions. The interaction logs cover the 351 students who
registered for the tool and show \emph{where} adoption broke down: which
features were reached, which were tried, and which were repeated. Survey 2
and Interview 2 cover students in the classes we visited, very few of whom
were using the tool at the time, and give accounts of \emph{why} it was
not taken up. The survey respondents are not the students the logs
describe, and we do not treat their accounts as explanations of any logged
user's disengagement.

\subsection{Adoption Failure}

\begin{figure}[thb]
    \centering
	\includegraphics[trim={0cm 0cm 0cm 0cm}, clip,width=1\linewidth]{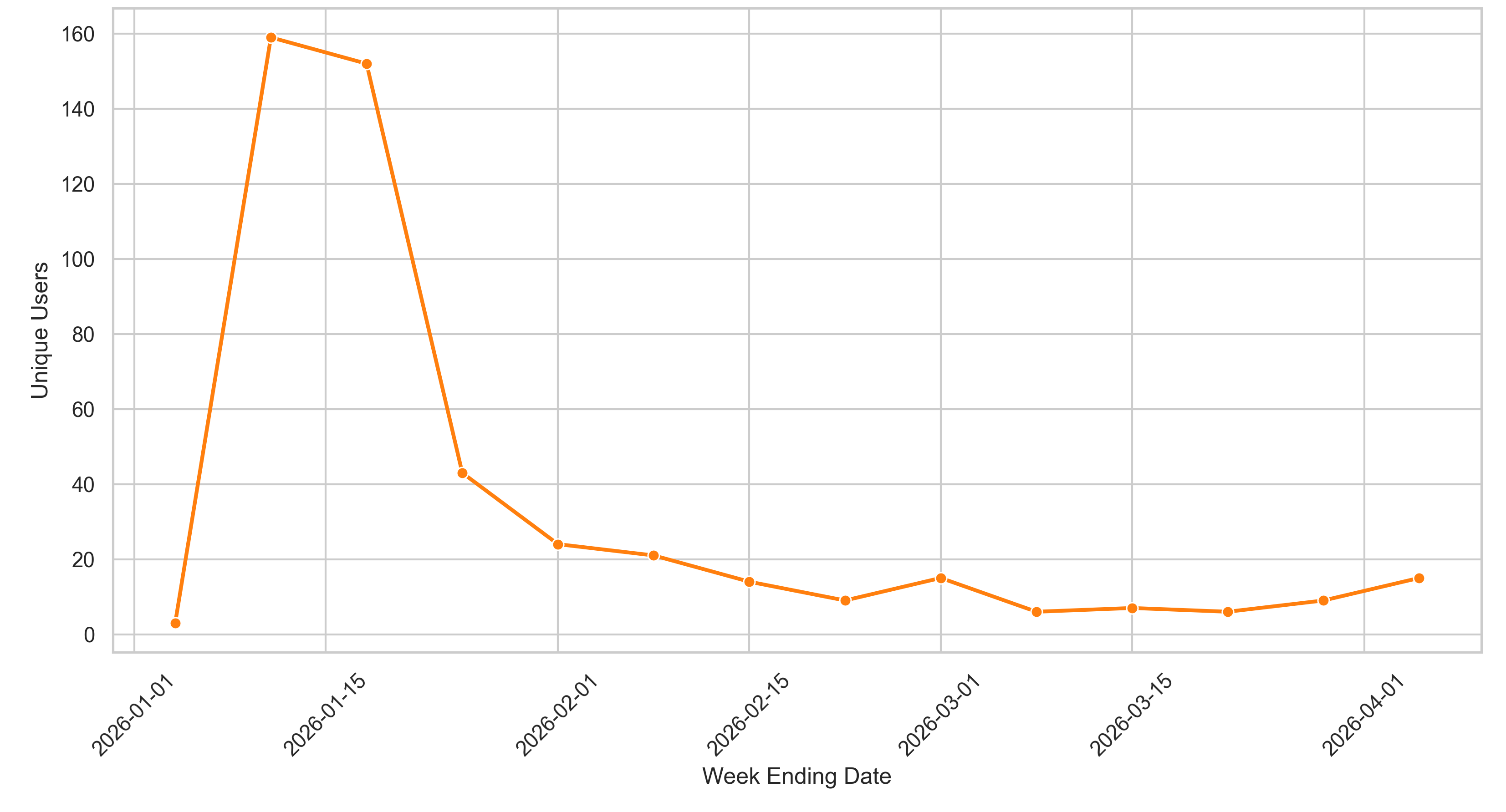}
	\caption{Users per week in Iteration II}
	\label{fig: weekly usage figure}
\end{figure}

Over the four-month deployment of Iteration II, 351 unique users
registered and generated over 21,000 interaction events. Onboarding was
strong, peaking at 159 weekly active users during the first full week of
classes (week of January 11, 2026). Engagement then fell sharply, as
Figure~\ref{fig: weekly usage figure} shows. By Week 3 (January 25),
weekly active users had dropped to 43, a 73.0\% decline from peak. By
Week 4 they had flattened to 24, or 15.1\% of peak. Only 70 users
(19.9\%) opened the tool at any point after the first month.

The logs give a fuller picture of the 351 registered users: 344
(98.0\%) opened their aggregated task list at least once, creating
4,728 calls to the task retrieval route. Forty-eight (13.7\%) went on to
create at least one sub-task, generating 334 calls to the decomposition
endpoint, 7.1\% the frequency of task retrieval. Seven students, 2.0\% of
registrations, used decomposition more than once. The break is therefore neither 
at reach, since the aggregation layer reached almost every registrant, nor at 
discoverability, since 48 students found the planning feature and used it. 
It falls at the transition from trial to repeated use.

\subsection{RQ1: Factors Causing Non-Adoption}

Survey 2 and Interview 2 produced the three themes in
Table~\ref{tab:codebook}. Because the surveys were administered in class,
respondents include students who tried the tool and stopped alongside
students who never began; very few reported using it at the time of
the survey.

Two baseline items in Survey 2, on time management and task management tools,
established the planning ecosystem students already had. Both allowed multiple
selections, so proportions are of the 61 respondents. For time management, 27 (44.3\%) used Google Calendar, 13
(21.3\%) Apple Calendar, and 5 Outlook. For task management: Google Tasks 
led at 11, followed by Apple Reminders at 6 and
Todoist at 3. Classifying each respondent by their complete set of
selections, 43 (70.5\%) used only digital tools, 7 (11.5\%) combined
digital and paper, 1 used paper alone, and 10 (16.4\%) reported no
planning system at all.

Most students already had a working digital setup, so
the tool arrived as a competitor rather than a solution. And a sixth of
respondents had no planning practice for the tool to attach to.

\subsubsection{Theme 1: Ecosystem Friction}

The first barrier was the digital distance between the tool and students'
active workspaces. Of the 20 respondents who answered the open-ended item,
four asked for better integration with the tools and devices they already
used, and three pointed to gaps in the LMS itself, where some courses had
no assignment data available. One wrote that instructors should
\textit{"have the teachers use the LMS consistently."} When the upstream
source is unreliable, the tool feels partial rather than comprehensive,
which removes much of the reason to check it.

Access friction compounded the problem. Because the tool ran as a separate
web application, students had to maintain an additional destination
precisely when cognitive resources were strained. As one interview
participant put it, \textit{"I would never open my calendar on my laptop.
I would probably always use my phone to check my calendar. I can't imagine
opening my laptop to see my to-do list."} The routines students described
were phone-based and reactive, checked in short gaps between other
activities, and a tool reachable only through a laptop browser sits
outside them. A well-designed tool still struggles when it is not where
students already are.

\subsubsection{Theme 2: Workflow Redundancy}

The second barrier was overlap with habits students already had. Asked
whether they would use the tool, 16 of 61 (26.2\%) chose the option
indicating they would stick with their existing set of tools. As one
participant explained, \textit{"I don't find that it's not usable, I just
prefer planning my tasks on paper."} For these students the tool did not
fail on usability but on necessity, asking them to replicate work they
already managed elsewhere.

The baseline data sharpens this. Fifty of 61 respondents already ran a
digital planning system, so the tool was not competing against the absence
of a solution but against an incumbent one that worked well enough. That
is a harder position than the design assumed. Adoption required students
not merely to try something new but to abandon something functional, and
the tool offered no capability their existing setup lacked beyond
deadline aggregation.

A second concern cut across groups. One participant explained their
hesitation: \textit{"That's the main reason why I'm not using it is
because it's so fresh and I don't. I don't want to rely on something
that's so new and then have it somehow break on me."} This trust barrier
is particular to student-developed tools, where users hesitate to invest
in habit change without confidence the software will persist.

\subsubsection{Theme 3: Cognitive Overhead}

The third barrier goes to the core tension of SRL tool design, and it is
where log data and self-report converge most directly. The logs showed 48 students trying task decomposition and 7 returning to it. The feature was found and used; what did not follow was repetition.

The qualitative data explains what that cost consisted of. One respondent
acknowledged the value of automated planning while noting that
\textit{"AI can breakdown and schedule tasks it would be great, but I
guess I'm asking a lot."} Students recognized the benefit of structured
planning but were unwilling to produce it manually, particularly when the
cost arrived alongside their heaviest workload. An interview participant
was blunter about the feature: \textit{"But also the subtask break-downs
but I don't know if that's really used, for me the feature is cool but I
don't do that for studying".} The issue is not awareness or disagreement
about value but a mismatch between the reflective, multi-step planning the
tool asked for and the reactive execution students default to under
pressure. SRL models assume learners can allocate metacognitive effort
during high-load periods; our data suggest that assumption is where
engagement breaks.


\subsection{RQ2: Challenges and Opportunities}
Survey 2, Interview 2, and the interaction logs surfaced both 
structural barriers that constrained adoption and clear signals about where future SRL tools can gain traction.

\subsubsection{Challenges.}

The deployment highlighted two practical hurdles that disrupted student adoption:

\emph{(1) LMS data inconsistency.}
The tool's usefulness was tied directly to how consistently instructors
used the LMS. Three of the 20 open-ended respondents cited incomplete
course data as a barrier, one writing simply that \textit{"Lots of
assignments don't show up for me"}. When assignment data is missing, the
core value proposition collapses, and students who hit those gaps had
little reason to return. This dependency sits beyond tool design: the
platform's effectiveness rested on upstream institutional practice the
development team had no influence over, and interface work cannot
compensate for absent source data.

\emph{(2) Curricular decoupling.}
Because the tool was not part of any course requirement, students treated
it as discretionary. Usage declined through the middle of the semester, at
points when planning support might in principle have been most useful, and
respondents described dropping non-mandatory tools first under deadline
pressure. Without a connection to course structure or assessment, a
planning tool competes as an optional task against high-stakes work. We
treat this adoption ceiling as a hypothesis worth testing rather than an
established result, having observed one voluntary deployment with no
mandatory condition to compare against.

\subsubsection{Opportunities.}

Despite these operational friction points, three clear data-driven opportunities 
emerged, signaling how future educational tools and university deployments should 
adapt:

\emph{(1) Demand Exists: }
The tool drew 351 registrations and 159 weekly active users in its first
week with no enrollment requirement, and reached 98\% of registrants with
its aggregation layer. Registration is a weak signal of intent, and some
uptake reflects curiosity about a tool built within the program. Even
discounted, the barrier here was not persuading students to try the tool
but keeping it in use afterward.

\emph{(2) Make it Complement:}
Manual decomposition saw measurably little use, while interview
participants described calendar export as the feature they were most
willing to keep, since it pushed structure into applications they already
opened. The contrast between a measured low for a feature demanding new
effort and a stated preference for one extending existing tools points
toward SRL tools working better as background utilities than as
destinations.

\emph{(3) Appetite for automation:}
Half of respondents (31 of 61) indicated they would use the tool with
minor changes, against 12 requiring major changes and 16 declining
outright. Read alongside Theme 3, where students named manual effort as
the obstacle, this suggests the objection was to operating the tool rather
than to its purpose.


\section{Discussion}

A co-designed, theoretically grounded SRL tool can still fail when it
conflicts with the workflows students rely on to survive a semester. Both
research questions point to the same pattern: students select and keep
tools based on immediate operational friction rather than long-term
benefit, consistent with effort expectancy as the dominant driver of
adoption \parencite{venkatesh2003user}. The decline is explicable as the joint effect of three conditions: a separate destination, manual planning effort, and data students could not fully trust, none of it tied to a formal requirement. This also reflects the intention-behaviour gap \parencite{sheeran2016intention}: half of respondents (31 of 61) said they would use the tool with minor changes, while the logs show a cohort in which seven students used the planning feature more than once. The two figures describe different groups, but the distance between stated willingness and observed persistence is what the construct names.

\subsection{The Scaffold-Adoption Paradox}

The feature offering the deepest self-regulatory value, task
decomposition, is the one students tried and did not repeat: 48 used it,
seven returned. The paradox is visible in that ratio alone, independent of
any account of it. Students who never took the feature up described
manual planning as an unaffordable cost under load, which is a plausible
reading of the ratio and not a demonstration of it. A tool decoupled from
the syllabus is easy to triage away, and planning effort is the first
thing triaged; on our evidence these are the same claim approached from
two sides rather than one claim with two confirmations.

The students who stood to gain most from SRL scaffolding were also least 
equipped to invest the metacognitive effort adoption required, consistent
with evidence that SRL interventions produce their weakest effects 
among students with the lowest baseline self-regulatory capacity 
\parencite{dorrenbacher2016}. Our own data show this concretely: a sixth 
of respondents reported no planning system at all, and they are the group a 
planning scaffold would most benefit and the least likely to sustain it. SRL
tools presuppose the capacity they are meant to build. Resolving the paradox 
therefore means bringing automated scaffolding into the environments where 
students already work, not asking them to change how they plan while under 
pressure.

\subsection{Connecting to the SRL Model}

Analyzing the patterns we found through Winne and Hadwin’s 
\parencite{winne1998studying, winne2018theorizing} COPES architecture reveals 
three structural mechanics driving this adoption breakdown:

\textbf{Metacognitive effort as a gatekeeper.} Standard models treat 
\textit{Operations}, such as task decomposition as tactics selected to manage 
workload. However, under high academic stress, manual planning introduces 
extraneous cognitive load \parencite{sweller2011cognitive}, leading students to 
rationally triage the scaffold away. When operational cost exceeds immediate 
relief, self-regulation is abandoned.

\textbf{One-time utility from unaligned conditions.} Optimizing external 
\textit{Conditions} without evaluating internal \textit{Standards} yields only 
short-term utility \parencite{molenaar2019designing}. While LMS integration 
successfully reduced retrieval friction, attracting 98.0\% of registrants the 
platform provided no mechanism for students to monitor progress against personal 
standards. Once deadlines were absorbed, the tool offered no further structural 
incentive for sustained re-engagement.

\textbf{Feedback loop decay in truncated cycles.} The platform scaffolded an 
incomplete SRL cycle. Supporting task definition, goal setting, and enactment 
(Phases 1–3) while omitting Phase 4 (\textit{Metacognitive Adaptation}) broke the 
recursive feedback loop. Without system feedback proving that planning improved 
efficiency, self-regulation felt like unrewarded overhead, directly driving user 
drop-off.

\subsection{Design Recommendations}

Based on our findings, we propose three design principles for 
building SRL tools that students can sustain under academic pressure.

\textbf{Zero-step integration.} Students disengaged when the tool required
a separate destination, and awareness of a dashboard does not produce
behavioural change when access creates friction
\parencite{jivet2017awareness}. SRL tools should live inside the systems
students already check.

\textbf{Automate the meta-work.} Decomposition was used at 7.1\% the rate
of task viewing, and students named manual effort as the reason. When
intrinsic load from coursework is already high, manual planning becomes
extraneous load competing with learning itself
\parencite{sweller2011cognitive}. Tools should provide a way to automate 
the breakdown and schedule so students engage with the output of planning 
rather than its production.

\textbf{Design for complementarity.} Most respondents already ran a
working digital system and had no reason to replace it. Platforms asking
students to abandon established habits will not gain traction
\parencite{sheeran2016intention}. SRL tools should project structured data
into the calendars and applications students already use.

Applying these principles within the LMS itself is, on our evidence, the most
promising route through the \textit{scaffold-adoption paradox}, though it is a
proposition our deployment motivates rather than tests. As the mandatory,
authoritative hub for course delivery, the LMS is the one place where zero-step
access, automation, and complementarity could hold simultaneously, shifting
self-regulation from opt-in "meta-work" toward a default. Two limits qualify
this. Content consistency would still depend on instructor practice, which no
interface change reaches. And whether native embedding also sustains the fourth
phase our tool omitted, metacognitive adaptation, remains open. We offer this as
the design hypothesis the next iteration should test.

\subsection{Limitations}

The study ran within a single community-engaged program at University of 
Victoia, with one cohort per iteration, which limits transferability.
Survey 2 was a convenience sample of students present during class visits;
students to whom the tool had been advertised at the start of term, rather than a 
sample of registered users. We read the open-ended responses as accounts of why 
the tool was not taken up, alongside the disengagement pattern visible in the 
logs. Only 20 respondents answered the open-ended items and Interview 2 had
four participants, so we report counts rather than percentages for the
smallest figures. Logs record events rather than intent. Two authors were
the tool's developers, and although a co-author with no involvement in
design or data collection worked independently through analysis, students
may have softened criticism knowing who built the tool. We cannot
establish that specific features caused non-adoption; the barriers
reported co-occurred with disengagement and are consistent with it.


\section{Conclusion and Future Work}

This study set out to understand why a co-designed, LMS-integrated SRL dashboard 
failed to achieve sustained adoption. We found that non-use was not a rejection 
of the tool's value, but a rational response to three dominant barriers: access 
friction, the pull of incumbent tools, and the meta-work burden of manual task 
decomposition. Our deployment suggests, though a single voluntary case cannot 
establish, that voluntary EdTech tools face a structural adoption ceiling without 
curricular integration. Our primary contribution is a set of 
empirically grounded design principles for non-intrusive SRL scaffolding, 
alongside a documented account of the scaffold-adoption paradox in a live 
university deployment. By treating non-use as a data source rather than a study 
failure, we provide a model for investigating EdTech adoption in authentic 
educational settings.

The next development cycle should embed the tool natively within the LMS,
extend calendar integration, and automate task decomposition to remove the
manual effort students identified. Research should examine whether minimal
curricular integration, such as a light-touch graded planning activity,
can bootstrap habit formation, and whether supporting metacognitive
adaptation, the phase our tool omitted, changes whether planning sustains
itself. Deployments across multiple institutions would test the
transferability of these principles beyond a single program.

\printbibliography

\end{document}